\documentclass[aps,prl,reprint,letterpaper,superscriptaddress,nofootinbib,longbibliography]{revtex4-2}

\usepackage{graphicx,xcolor}
\usepackage[colorlinks=true,linkcolor=.,citecolor=blue,urlcolor=blue]{hyperref}
\AtBeginDvi{}
\begin{document}
\title{Deterministically generating maximally entangled Dicke states and observing cooperatively accelerated multiphoton emission}
\author{Ri-Hua Zheng}
\affiliation{Fujian Key Laboratory of Quantum Information and Quantum Optics, College of Physics and Information Engineering, Fuzhou University, Fuzhou 350108, China}
\author{Jia-Hao L\"{u}}
\affiliation{Fujian Key Laboratory of Quantum Information and Quantum Optics, College of Physics and Information Engineering, Fuzhou University, Fuzhou 350108, China}
\author{Wen Ning}
\affiliation{Fujian Key Laboratory of Quantum Information and Quantum Optics, College of Physics and Information Engineering, Fuzhou University, Fuzhou 350108, China}
\author{Li-Hua Lin}
\affiliation{Fujian Key Laboratory of Quantum Information and Quantum Optics, College of Physics and Information Engineering, Fuzhou University, Fuzhou 350108, China}
\affiliation{Hefei National Laboratory, Hefei 230088, China}
\author{Yan Xia}
\email{xia-208@163.com}
\affiliation{Fujian Key Laboratory of Quantum Information and Quantum Optics, College of Physics and Information Engineering, Fuzhou University, Fuzhou 350108, China}
\author{Zhen-Biao Yang}
\email{zbyang@fzu.edu.cn}
\affiliation{Fujian Key Laboratory of Quantum Information and Quantum Optics, College of Physics and Information Engineering, Fuzhou University, Fuzhou 350108, China}
\affiliation{Hefei National Laboratory, Hefei 230088, China}
\author{Shi-Biao Zheng}
\email{t96034@fzu.edu.cn}
\affiliation{Fujian Key Laboratory of Quantum Information and Quantum Optics, College of Physics and Information Engineering, Fuzhou University, Fuzhou 350108, China}
\affiliation{Hefei National Laboratory, Hefei 230088, China}

\begin{abstract}
Dicke states, where $N$ qubits equally share $n$ excitations, represent a paradigmatic type of multipartite entangled
states. These states play a central role in understanding cooperatively enhanced radiation of
atoms, and are valuable resources for quantum technologies. When $N$ is fixed, Dicke states with $n$ equal or closest to $N/2$ exhibit the (nearly) strongest superradiance and maximal entanglement, and are most metrologically advantageous.
However, such Dicke states involving more than 4 qubits, with fidelities unambiguously exceeding 0.5, have not been generated in a deterministic manner. We here demonstrate a scalable scheme for deterministically generating such states. The experiment is performed with a
superconducting circuit, where Dicke states of 7 qubits sharing 2 and 3 excitations are generated by resonantly coupling them to a bus resonator for a suitable duration, so that the photons initially stored in the resonator are almost perfectly transferred to and evenly distributed among the qubits. The nonclassical
features of the produced Dicke states are verified by measuring their Wigner
functions and pairwise concurrences. We
further investigate multiphoton emission accelerated by the cooperative effect of these produced Dicke states.
\end{abstract}
\maketitle

\vskip0.5cm

\narrowtext

\bigskip Entanglement represents one of the most radical departures of
quantum mechanics from classical physics \cite{RevModPhys.81.865}. When two or more particles
are in certain entangled states, they can exhibit correlations that are
stronger than any local hidden-variable theory allows \cite{RevModPhys.86.419}. Besides its fundamental importance,
quantum entanglement is an essential resource that underpins a variety of
quantum information technologies, ranging from quantum computation \cite{PhysRevLett.86.5188} to
quantum cryptography \cite{PhysRevLett.67.661}. Another application of multipartite entangled
states is quantum-enhanced metrology, which aims to achieve a measurement
precision surpassing the standard quantum limit (SQL) \cite{RevModPhys.90.035005,RevModPhys.89.035002}. In principle,
the Heisenberg limit can be reached using the $N$-qubit
Greenberger--Horne--Zeilinger (GHZ) state \cite{ref7}, whose quantum coherence enables
the signal-to-noise ratio to scale with $N$ \cite{ref8,PhysRevLett.106.130506}, surpassing the SQL by a
factor of $\sqrt{N}$. However, this coherence is extremely vulnerable to
noises. With the increase of $N$, the available contrast is decreased,
quickly cancelling out the $\sqrt{N}$ enhancement \cite{RevModPhys.90.035005,RevModPhys.89.035002}.

Dicke states represent another type of useful multiqubit
entangled states \cite{PhysRev.93.99}, defined as uniform superpositions of all components
with the same excitation number $n$ in an $N$-qubit system, exemplified by
the W state \cite{PhysRevA.62.062314}, where an excitation is equally distributed among $N$ qubits.
In the seminal paper \cite{PhysRev.93.99}, Dicke discovered that multiple two-level
emitters in such states can exhibit enhanced cooperative spontaneous radiation, a
phenomenon referred to as superradiance, which has been experimentally demonstrated \cite{PhysRevLett.76.2049,PhysRevLett.130.163602,ref55,Angerer2018}. In addition to fundamental
interest, such states are useful in quantum technology. In distinct contrast
to GHZ states, such states are robust against local noises and qubit loss,
offering the possibility to realize noisy quantum-enhanced metrology \cite{PhysRevLett.107.080504,k3bb-yfdv,ref14,ref15,PhysRevA.109.052615}
and quantum networks \cite{ref17}. For a fixed qubit number, the properties of the
Dicke states depend upon $n$. When $n$ is equal to $N/2$ for even $N$, or to $(N\pm1)/2$ for odd $N$, they display the
(nearly) strongest cooperative effect \cite{PhysRev.93.99} and maximal entanglement \cite{PhysRevA.109.052615}, and contain the maximal quantum Fisher
information \cite{ref18}. So far, maximally entangled Dicke states have been generated in many
optical experiments \cite{PhysRevLett.107.080504,PhysRevLett.98.063604,PhysRevLett.103.020504,PhysRevLett.103.020503,PhysRevLett.105.250501,PhysRevLett.109.173604,PhysRevLett.130.223601,w6fl-nx59}, where multiple photons were projected onto
desired entangled states by postselecting the desired
coincidence events.

On the other hand, enduring efforts have been devoted to deterministically producing Dicke states. The past two decades have witnessed many deterministic implementations of W states with different types of
matter qubits, including neutral atoms \cite{ref27}, trapped ions \cite{ref29,PhysRevLett.117.140502}, and
superconducting qubits \cite{ref33,PhysRevA.86.053838,ref35,PhysRevLett.124.013601}, as well as demonstrations of cooperatively enhanced qubit--resonator couplings with W states \cite{PhysRevA.86.053838,ref35,PhysRevLett.124.013601,PhysRevLett.103.083601}. In an ion trap experiment \cite{PhysRevLett.109.260502}, the four-qubit Dicke state with two excitations was produced. In superconducting circuits, such a Dicke state with fidelities higher than 0.5 has been generated with sequences of gates \cite{Mukherjee2020,Aktar2022}. However, it remains highly desirable to deterministically generate maximally entangled Dicke states at larger scales, despite experimental observations of multipartite entanglement in mixtures of multiple Dicke-state components produced in Bose--Einstein condensates \cite{ref14,ref15,PhysRevLett.112.155304}, which lack a dominant component with a population exceeding 50\%. Recently,
schemes have been proposed to generate general Dicke states for multiple
matter qubits by unitary dynamics \cite{k3bb-yfdv,ref18,PhysRevLett.132.153603} or by measurement and feedback
\cite{9gjk-rgql}, but experimental realizations remain outstanding.

We here demonstrate a scheme for deterministically generating symmetric
Dicke states for multiple superconducting qubits controllably coupled to a
bus resonator, which is initially prepared in a Fock state $\left\vert
n\right\rangle $. The superconducting qubits to be entangled are tuned on
resonance with the resonator, where they collectively interact with the
resonator by photon exchange. After a specific interaction time, the photons
stored in the resonator can be approximately transferred to and equally
shared by the qubits. Such a distribution of $n$ excitations results in the
$n$-excitation symmetric Dicke state. We generate the 2- and 3-excitation
Dicke states in a 7-qubit system. We characterize the
produced Dicke states by mapping out their Wigner functions and by measuring
the pairwise concurrences of the involved qubits. We further demonstrate the
cooperative behaviors of the produced Dicke states. The results show that
the collective effect of the qubits in the Dicke states enables the
multiphoton emission to be significantly speeded up.

The theoretical model under consideration involves $N$ qubits resonantly
coupled to a bus resonator. In the interaction picture, the interaction
between the qubits and the resonator is described by the Tavis-Cummings (TC)
model \cite{PhysRev.170.379}, whose Hamiltonian (setting $\hbar =1$) is given by%
\begin{equation}
H=\lambda (a^{\dagger }J_{-}+aJ_{+}),
\end{equation}%
where $J_{+}=J_{-}^{\dagger }=\sum_{j=1}^{N}\left\vert e\right\rangle
_{j}\left\langle g\right\vert $ with $\left\vert e\right\rangle _{j}$ and $%
\left\vert g\right\rangle _{j}$ being the upper and lower levels of the $j$th
qubit, $a^{\dagger }$ and $a$ denote the creation and annihilation operators
for the photonic mode in the resonator, and $\lambda $ represents the
qubit-resonator coupling strength. In the symmetric subspace, the collective
behavior of these qubits is mathematically equivalent to a large spin with a
total angular momentum $J=N/2$. The projection of the spin on the $z$ axis, $%
J_{z}=\frac12\sum_{j=1}^{N}(\left\vert e\right\rangle _{j}\left\langle
e\right\vert -\left\vert g\right\rangle _{j}\left\langle g\right\vert )$,
ranges from $-N/2$ to $N/2$. The collective qubit state with $J_{z}=m$
corresponds to a symmetric Dicke state $\left\vert D_{N}^{k}\right\rangle $
with $k=N/2+m$, given by%
\begin{equation}
\left\vert D_{N}^{k}\right\rangle =(C_{N}^{k})^{-1/2}\sum P_{k}\left\vert
e_{1}...e_{k},g_{k+1}...g_{N}\right\rangle ,
\end{equation}%
where $\sum P_{k}$ represents the sum of all distinct permutations that do not change the total excitation number.

The TC\ model has a U(1) symmetry, manifested by the conservation of the
total excitation number, $a^{\dagger }a+J_{z}+N/2$. When the resonator is
initially in the $n$-photon Fock state $\left\vert n\right\rangle $ and the
qubits are in the ground state $\left\vert D_{N}^{0}\right\rangle $, the
system evolves in the symmetric $n$-excitation subspace \{$\left\vert
D_{N}^{0}\right\rangle \left\vert n\right\rangle ,\left\vert
D_{N}^{1}\right\rangle \left\vert n-1\right\rangle ,\ldots,\left\vert
D_{N}^{n}\right\rangle \left\vert 0\right\rangle $\}. In such a symmetric
subspace, the system Hamiltonian can be rewritten as
\begin{equation}
H_{d}=\sum_{j=1}^{n}\Omega _{j}\left\vert D_{N}^{j}\right\rangle
\left\langle D_{N}^{j-1}\right\vert \otimes \left\vert n-j\right\rangle
\left\langle n-j+1\right\vert +H.c.,
\end{equation}%
where $\Omega _{j}=\lambda \sqrt{j(n-j+1)N_{j}}$, with $N_{j}=N-j+1$. Under
the condition $\left\vert 1-\sqrt{N_{j}/\bar{N}}\right\vert \ll 1
$ where $\bar{N}=\frac{1}{n}\sum_{j=1}^{n}N_{j}$, we can replace the
factor $N_{j}$ in the square root of $\Omega _{j}$ with $\bar{N}$%
, and the $n$ photons, initially stored in the resonator, are approximately
transferred to the $N$-qubit system, which evolves from the ground state $\left\vert
D_{N}^{0}\right\rangle $ to the $n$-excitation Dicke state $\left\vert
D_{N}^{n}\right\rangle $ at the time $\pi /\left( 2\sqrt{\bar{N}}%
\lambda \right) $. Without considering experimental imperfections, the
fidelities of the Dicke states $\left\vert D_{7}^{2}\right\rangle $ and $%
\left\vert D_{7}^{3}\right\rangle $ produced in this way are 99.4\% and 97.9\%,
respectively. The method for transferring quanta from a bosonic mode to the
collective state of $N$ qubits has been proposed in ion traps \cite{PhysRevA.80.052302}.
However, experimental implementations of this scheme have been restricted to the single-excitation case \cite{PhysRevA.86.053838,ref35,PhysRevLett.124.013601,PhysRevA.80.052302}.

\begin{figure}[tbp]
\centering
\includegraphics[width=\columnwidth]{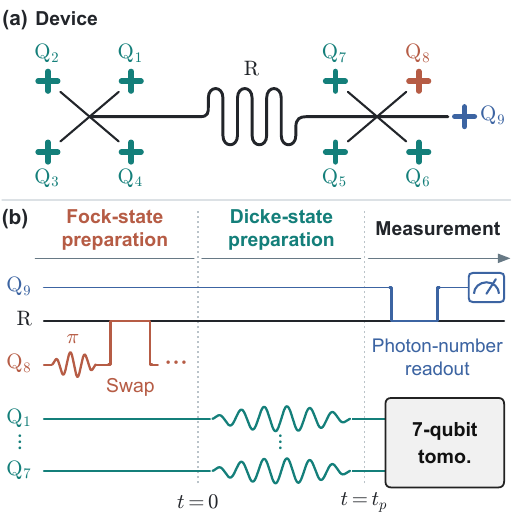}
\caption{(color online). Experimental system. (a) Sketch of the experimental
system. The system contains 10 frequency-tunable superconducting qubits,
all connected to a bus resonator (R) with
a fixed frequency $\omega_c/(2\pi)=5.796\,\mathrm{GHz}$. The first seven qubits (Q$_{1}$ to Q$_{7}$) are used as the
test qubits forming the Dicke state $\left\vert D_{7}^{n}\right\rangle $ (%
$n=2,3$), Q$_{8}$ serves as the ancilla to prepare R in the Fock state $%
\left\vert n\right\rangle $, and Q$_{9}$ is used to read out the output
state of R. Q$_{10}$ is unused in the experiment and not shown here. (b) Experimental pulse. The experiment starts by preparing R in the Fock state $\left\vert n\right\rangle$ with the assistance of Q$%
_{8}$, which transfers photons from the external microwave source to R one
by one. Then a parametric modulation is applied to each of the test qubits,
mediating a collective sideband swapping coupling between these qubits and
R. After a preset time, the parametric modulations are switched off,
following which the output state of the system is detected. The collective
state of the test qubits is measured by joint state tomography, and R's
photon number population is extracted by coupling Q$_{9}$ to R and monitoring
its Rabi signal.}
\end{figure}

The experiment is performed with a circuit quantum electrodynamics (QED)
architecture involving 10 frequency-tunable superconducting qubits and a bus
resonator (R) with a fixed frequency $\omega_c/(2\pi)=5.796\,\mathrm{GHz}$, as shown in Fig.~1(a).
The Dicke state generation is demonstrated with the first 7 qubits, labeled
from Q$_{1}$ to Q$_{7}$, which are nearly homogeneously coupled to R with
the on-resonant coupling strengths $\lambda_{\mathrm{bare}}/(2\pi)\sim20$ MHz. Q$_{8}$ and Q$_{9}
$ serve as ancillas for preparing the initial Fock state of the resonator
and for reading out its output state, respectively. The photonic decaying
time of R is $2.5~\mu\mathrm{s}$. For the 10 qubits, $T_1$ ranges from $9.1$ to $32.6~\mu\mathrm{s}$ and $T_2^*$ from $1.8$ to $3.0~\mu\mathrm{s}$. The system parameters are detailed in \textcolor{black}{Sec.~S1\,B} of the Supplemental Material~\cite{ref43}\nocite{PhysRevLett.137.150201,PhysRevA.86.022305,PhysRevB.87.220505,PhysRevLett.131.113601,RevModPhys.93.025005,PhysRevApplied.7.054020,Bravyi2021,Guta2020,Smolin2012,Wootters1998,Davis2021,Davis2023SpinCoherent,Lambert2026QuTiP5}. Before the experiment, each qubit is initialized
to the ground state at its idle frequency. To prepare the Dicke state $%
\left\vert D_{7}^{2}\right\rangle $, we first drive R from the vacuum state $%
\left\vert 0\right\rangle $ to the Fock state $\left\vert 2\right\rangle $
with the assistance of Q$_{8}$ \cite{ref44,ref45,PhysRevLett.115.260403}. The experimental pulse is sketched
in Fig.~1(b). The thus-prepared $\left\vert 2\right\rangle $-state has a fidelity
of $(88.4\pm1.8)\%$. The infidelity is mainly caused by the photon loss of R during the process.

Following the preparation of the Fock state $\left\vert 2\right\rangle $, Q$%
_{j}$ ($j=$1 to 7) is subjected to a parametric modulation, which resonantly
couples Q$_{j}$ to R at the first upper sideband with respect to the
frequency modulation (see \textcolor{black}{Sec.~S2} of the Supplemental Material~\cite{ref43}). The collective
sideband interaction between these test qubits and R is governed by the
Hamiltonian of Eq. (1) with $\lambda/(2\pi)=3.54\,\mathrm{MHz}$. After a preset duration, the
modulations are switched off, so that the test qubits are effectively
decoupled from R. Then their joint state is measured by quantum state
tomography. The photon number distribution of R can be extracted with the
assistance of Q$_{9}$ (see \textcolor{black}{Sec.~S3\,B} of the Supplemental Material~\cite{ref43}). Figure~2(a) presents the temporal evolutions of the
measured populations $P_{2,0}$, $P_{1,1}$, and $P_{0,2}$, where the two
subscripts of $P$ denote the photon number of R and the total excitation
number of the qubits, respectively. As expected, $P_{1,1}$ exhibits a
cosinusoidal oscillatory pattern. The measured results are
in good agreement with numerical simulation (dashed lines). The results show
that the 2-excitation population of the 7 test qubits
reaches the maximum $(86.3\pm3.3)\%$ at the time $t_p=30\,\mathrm{ns}$.
The two excitations are shared by the 7 test qubits,
which means that these qubits are nearly in the Dicke state $\left\vert
D_{7}^{2}\right\rangle $.

\begin{figure}[tbp]
\centering
\includegraphics[width=\columnwidth]{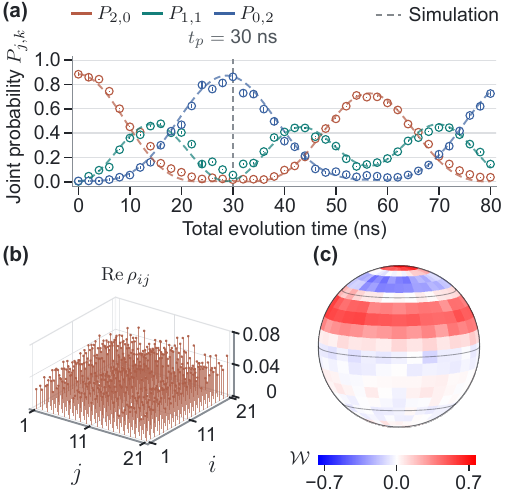}
\caption{(color online). Generation and characterization of the Dicke state $%
\left\vert D_{7}^{2}\right\rangle $. (a) Measured $P_{2,0}$, $P_{1,1}$, and $%
P_{0,2}$ versus the interaction time. Here $P_{j,k}$ denotes the probability
of detecting R in the Fock state $\left\vert j\right\rangle $ and $k$ qubits
in the excited state $\left\vert e\right\rangle $. The dashed lines denote
numerical results. Initially, all the 7 test qubits are in the ground state,
and R is prepared in $\left\vert 2\right\rangle $. (b) Measured density
matrix of $\left\vert D_{7}^{2}\right\rangle $, produced after the
collective interaction time 30~ns. For clarity, we here only display the real parts of the matrix
elements in the 2-excitation subspace, where local numerical $Z$ rotations are applied to correct for the phases of the elements. (c) Reconstructed Wigner function.}
\end{figure}

The density matrix $\rho$ of the 7 test qubits, measured at the time $t=30\,\mathrm{ns}$, is shown in Fig.~2(b), where the phase differences between different
2-excitation components, resulting from the nonhomogeneousness of the
system, are corrected for with numerical $Z$ rotations. For clarity, the
matrix elements associated with the total excitation number $n_{e}\neq 2$
are not displayed. This
measured density matrix ($\rho _{mea}$) has a fidelity of ${\cal F}%
=\left\langle D_{7}^{2}\right\vert \rho _{mea}\left\vert
D_{7}^{2}\right\rangle\simeq85.3\%$ to the ideal two-excitation Dicke
state. The infidelity is mainly caused by the imperfection of the prepared
Fock state $\left\vert 2\right\rangle $. The other error originates from the
imperfections of the realized TC model, including the energy relaxations and
dephasing noises of the qubits, photon loss of the resonator, and
nonhomogeneous inherent qubit-qubit couplings. The error budget is detailed
in \textcolor{black}{Sec.~S7\,B} of the Supplemental Material~\cite{ref43}.

The nonclassical feature of the produced Dicke state can be revealed by the
Wigner function (WF), defined as \cite{PhysRevLett.134.150406,PhysRevA.96.022117,ref49,PhysRevA.49.4101}
\begin{equation}
{\cal W}(\theta ,\varphi )=\mathrm{Tr}\bigl[\rho U(\theta ,\varphi )\Pi U^{\dagger
}(\theta ,\varphi )\bigr]\text{,}
\end{equation}%
where $U(\theta,\varphi)=\bigotimes_{j=1}^{N}
\exp[i(\theta/2)(\sin\varphi\,\sigma_j^x-\cos\varphi\,\sigma_j^y)]$, $\Pi=\sum_{k=0}^{N}w_k\mathcal{P}_k$, $%
\mathcal{P}_k$ represents the projection onto the $k$-excitation subspace, and $w_{k}
$ is the north-pole Stratonovich--Weyl eigenvalue. The WF corresponds to a
quasiprobability distribution function over the Bloch sphere, thereby remaining non-negative for any classical state.
Therefore, the presence of negative values of the WF serves as a signature of nonclassicality. Figure~2(c) shows the
reconstructed WF of the output Dicke state $\left\vert
D_{7}^{2}\right\rangle $, whose values are negative at $\theta=27^\circ$ and $36^\circ$ for all sampled $\varphi$ (see \textcolor{black}{Sec.~S5\,B} of the Supplemental Material~\cite{ref43}). The nonclassicality can be quantified by the nonclassical
volume \cite{ref51,ref52}, which is defined as the magnitude of the integral of the WF
over all negatively valued regions divided by its integral over the full sphere,
\begin{equation}
V=\left|\int_{{\cal W}<0} {\cal W}\,d\Omega\right|\big/\int {\cal W}\,d\Omega,\quad
d\Omega=\sin\theta\,d\theta\,d\varphi.
\end{equation}%
The produced Dicke state has a nonclassical volume of $0.357$, which further
verifies the quantum character of the produced multiqubit entangled state.

Another remarkable feature of the Dicke state is that the associated quantum
entanglement is robust against loss of qubits. When $N$ qubits are in the state $%
\left\vert D_{N}^{k}\right\rangle $ with $0<k<N$, there exists entanglement
between any pair of qubits even if all the others are discarded, which is in
distinct contrast with the GHZ state, whose entanglement properties
completely disappear even if only one qubit is lost. For the state $%
\left\vert D_{N}^{k}\right\rangle $, when the degrees of freedom of $N-2$
qubits in the state are traced out, the remaining two qubits are in the
entangled state%
\begin{eqnarray}
&&\bigl[2k(N-k)\left\vert \psi \right\rangle \left\langle \psi \right\vert
+k(k-1)\left\vert ee\right\rangle \left\langle ee\right\vert +  \nonumber \\
&&(N-k)(N-k-1)\left\vert gg\right\rangle \left\langle gg\right\vert
\bigr]/\bigl(N^{2}-N\bigr),
\end{eqnarray}%
where $\left\vert \psi \right\rangle =(\left\vert eg\right\rangle
+\left\vert ge\right\rangle )/\sqrt{2}$ is the two-qubit maximally entangled
state. This implies that these two qubits are in an entangled state with the
concurrence
\begin{equation}
{\cal C}=\frac{2\bigl[k(N-k)-\sqrt{k(k-1)(N-k)(N-k-1)}\bigr]}{N(N-1)}.
\end{equation}%
For the ideal Dicke state $\left\vert D_{7}^{2}\right\rangle $, this
concurrence is equal to 0.18. Due to the experimental imperfections, the
pairwise concurrences measured for $\left\vert D_{7}^{2}\right\rangle $ are
not homogeneous, ranging from 0.13 to 0.21, as detailed in \textcolor{black}{Sec.~S4\,C} of the Supplemental Material~\cite{ref43}.

\begin{figure}[tbp]
\centering
\includegraphics[width=\columnwidth]{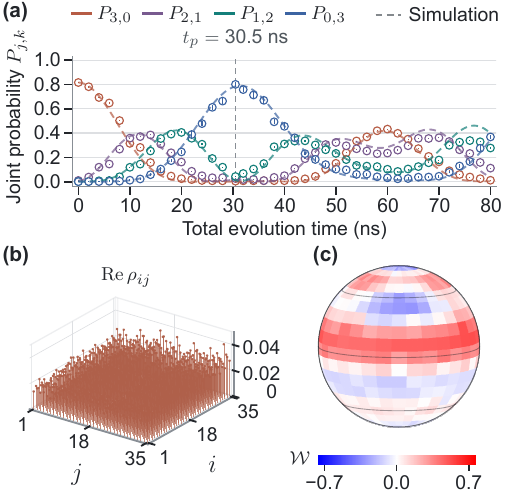}
\caption{(color online). Generation and characterization of $\left\vert
D_{7}^{3}\right\rangle $. (a) Evolutions of the measured populations $P_{3,0}
$, $P_{2,1}$, $P_{1,2}$, and $P_{0,3}$. All the 7 test qubits are initially
in the ground state, and R starts with $\left\vert 3\right\rangle $. (b)
Real part of the reconstructed 7-qubit density matrix in the 3-excitation
subspace after local numerical $Z$ rotations. (c)
Measured Wigner function.}
\end{figure}

\bigskip To generate the 3-excitation Dicke state $\left\vert
D_{7}^{3}\right\rangle $, we first prepare R in the Fock state $\left\vert
3\right\rangle $ with the fidelity of $(81.6\pm0.8)\%$. Following this, the 7 test qubits
are simultaneously tuned on resonance with R. Figure~3(a) displays evolutions of
the measured populations $P_{3,0}$, $P_{2,1}$, $P_{1,2}$, and $P_{0,3}$. The
results show that the three photons are approximately transferred to the 7
test qubits after a collective interaction with the duration $t_p=30.5\,\mathrm{ns}$. The produced state has a probability of $(80.1\pm1.9)\%$ of being populated in the 3-excitation subspace.
Figure~3(b) shows the reconstructed density matrix projected onto the 3-excitation
subspace. Such a state has a fidelity
of $74.1\%$ to the ideal 3-excitation Dicke state $\left\vert
D_{7}^{3}\right\rangle $. The measured pairwise concurrences range from 0.09 to 0.15. We further reveal the quantum coherences among the 35 superposed components with the measured WF, displayed in Fig.~3(c). The nonclassical
volume calculated with this reconstructed WF has a value of 0.438.

\begin{figure}[tbp]
\centering
\includegraphics[width=\columnwidth]{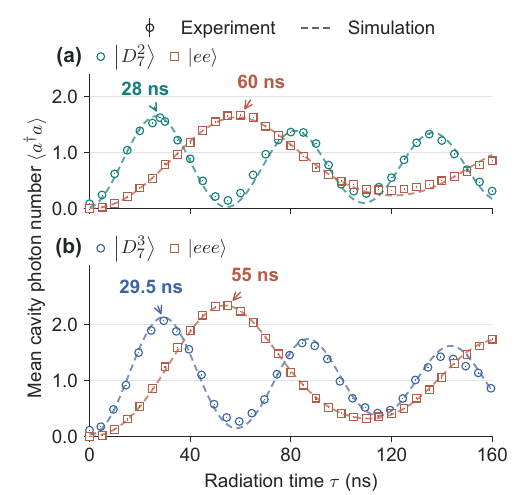}
\caption{(color online). Cooperatively accelerated multiphoton emission. In (a) and (b), the
circles denote the measured mean photon numbers of R versus the
interaction time following preparation of $\left\vert D_{7}^{2}\right\rangle
$ and $\left\vert D_{7}^{3}\right\rangle $, and the squares represent
the evolutions of the mean photon numbers of R interacting with two and
three excited qubits, respectively. Dashed curves denote numerical simulations.}
\end{figure}

We now turn to the cooperative behaviors of the produced Dicke states coupled to a resonator. When the resonator decay rate is much larger than the qubit--resonator coupling strength, Dicke states can exhibit superradiance \cite{ref55,Angerer2018}, manifested by a nonlinear scaling of the emission intensity with the number of qubits. In the opposite regime, these states enable enhanced reversible emission of photons. This enhancement has been demonstrated experimentally for the single-photon case \cite{PhysRevA.86.053838,ref35,PhysRevLett.124.013601,PhysRevLett.114.023602}. We here focus on cooperatively accelerated multiphoton emission. We first investigate the collective behavior of the produced Dicke state $\vert D_7^2\rangle$.
\mbox{Figure~4(a)} presents the measured mean
photon number of R versus the interaction time following the preparation of $%
\left\vert D_{7}^{2}\right\rangle $ (green circles). The photon number
reaches the maximum $1.63\pm0.01$ after a duration of $28\,\mathrm{ns}$. To reveal the
cooperation-accelerated emission, we also present the photon number evolution
with two qubits initially in $\left\vert ee\right\rangle $ (squares)
observed in an independent experiment. In this case, the observed photon
number reaches the maximum value $1.67\pm0.02$ after an interaction time of $60\,\mathrm{ns}$, which is about twice as long as that needed for the Dicke state $\left\vert D_7^2\right\rangle$.

Figure~4(b) displays the evolution of the measured mean photon number versus the
interaction time following the generation of the Dicke state $\left\vert
D_{7}^{3}\right\rangle $. The maximum photon number $2.07\pm0.01$ is observed after a duration of $29.5\,\mathrm{ns}$. When the resonator interacts
with 3 initially excited qubits, the observed photon number reaches the maximum $2.34\pm0.01$ after the duration of $55\,\mathrm{ns}$. These results confirm the cooperative
speedup of multiphoton emission with Dicke states containing multiple
excitations. Due to experimental imperfections, the measured maximal probability $(43.3\pm0.2)\%$ for the produced $\vert D_7^3\rangle$ emitting 3 photons to R is smaller than that $(66.4\pm0.7)\%$ with $\vert eee\rangle$. Without these imperfections, the maximal 3-photon emission probabilities for $\vert D_7^3\rangle$ and $\vert eee\rangle$ are $97.9\%$ and $80.1\%$, respectively (see \textcolor{black}{Sec.~S6} of the Supplemental Material~\cite{ref43}).

The Dicke state can also be generated with the $N$-qubit Lipkin-Meshkov-Glick
model \cite{ref18,PhysRevLett.132.153603}, where each qubit is equally coupled to all of the others and
driven by an external field. This model can be engineered in the present
system by dispersively coupling the qubits to the bus resonator \cite{PhysRevLett.134.150406}. Based
on this model, the resonator remains in the vacuum state during the Dicke
state preparation. Following this, the qubits can be tuned on resonance with
the resonator. The resulting cooperatively accelerated emission allows fast production of
multiphoton Fock states, which can be used as a resource for estimating
slight frequency shifts or phase-space displacements with a precision
approaching the Heisenberg limit [\citealp{ref56},~\citealp{ref53},~\citealp{ref57}].

In conclusion, we have demonstrated a scheme for controlled
generation of Dicke states for $N$ qubits in a circuit QED system, featuring many qubits controllably coupled to
a bus resonator. The photons of a Fock state stored in the
resonator can be nearly perfectly transferred to the qubits collectively
interacting with the resonator when the photon number is smaller than half the qubit number. This drives the qubits into a symmetric
Dicke state, where the excitations are equally shared by the qubits. The
nonclassicality of the produced Dicke state is confirmed by reconstructing
the density matrix and by measuring the WF. The results verify
each qubit is highly entangled with any other in the Dicke state, confirming
the multipartite entanglement feature. Furthermore, we reveal the speedup of multiphoton emission enabled by the cooperative effect of Dicke states.

This work was supported by Quantum Science and Technology-National Science
and Technology Major Project (Grant No. 2021ZD0300200), the National Natural
Science Foundation of China (Grant Nos. 12474356, 12475015, and
62471143), and the Key Program of the Natural Science Foundation of Fujian
Province (Grant No. 2024J02008).

\def\Eprint#1#2{\arxivlink{#1}#2\endlink}
\def\arxivlink#1arXiv:#2\endlink{arXiv:\href{#1}{#2}}

\end{document}


\title{Supplemental Material for ``Deterministically generating maximally entangled Dicke states and observing cooperatively accelerated multiphoton emission''}
\author{Ri-Hua Zheng}
\affiliation{Fujian Key Laboratory of Quantum Information and Quantum Optics, College of Physics and Information Engineering, Fuzhou University, Fuzhou 350108, China}
\author{Jia-Hao L\"{u}}
\affiliation{Fujian Key Laboratory of Quantum Information and Quantum Optics, College of Physics and Information Engineering, Fuzhou University, Fuzhou 350108, China}
\author{Wen Ning}
\affiliation{Fujian Key Laboratory of Quantum Information and Quantum Optics, College of Physics and Information Engineering, Fuzhou University, Fuzhou 350108, China}
\author{Li-Hua Lin}
\affiliation{Fujian Key Laboratory of Quantum Information and Quantum Optics, College of Physics and Information Engineering, Fuzhou University, Fuzhou 350108, China}
\affiliation{Hefei National Laboratory, Hefei 230088, China}
\author{Yan Xia}
\email{xia-208@163.com}
\affiliation{Fujian Key Laboratory of Quantum Information and Quantum Optics, College of Physics and Information Engineering, Fuzhou University, Fuzhou 350108, China}
\author{Zhen-Biao Yang}
\email{zbyang@fzu.edu.cn}
\affiliation{Fujian Key Laboratory of Quantum Information and Quantum Optics, College of Physics and Information Engineering, Fuzhou University, Fuzhou 350108, China}
\affiliation{Hefei National Laboratory, Hefei 230088, China}
\author{Shi-Biao Zheng}
\email{t96034@fzu.edu.cn}
\affiliation{Fujian Key Laboratory of Quantum Information and Quantum Optics, College of Physics and Information Engineering, Fuzhou University, Fuzhou 350108, China}
\affiliation{Hefei National Laboratory, Hefei 230088, China}
\maketitle
\begingroup
\renewcommand{\baselinestretch}{1.0}\selectfont
\vspace{-6pt}\tableofcontents
\endgroup
\clearpage

\linespread{1.30}\selectfont
\setlength{\textfloatsep}{13pt plus 2pt minus 2pt}
\setlength{\intextsep}{13pt plus 2pt minus 2pt}
\setlength{\abovedisplayskip}{9pt plus 2pt minus 2pt}
\setlength{\belowdisplayskip}{9pt plus 2pt minus 2pt}
\enlargewiringpage{8bp}
\section{Device Parameters and Pulse Sequence}
\label{sec:device}
\vspace{-15bp}
\subsection{Control Electronics and Wiring}
\suppwiringfigure{figS1.pdf}{Control electronics, wiring, and ten-qubit chip. (a) Microwave sources (MS) supply local oscillators (LO) for in-phase/quadrature (I/Q) mixing. DAC and ADC are digital-to-analog and analog-to-digital converters, respectively. A bias tee combines direct current (DC) and fast $Z$ pulses~\cite{PhysRevLett.137.150201}. RC labels resistor--capacitor filters. JPA and HEMT denote the Josephson parametric amplifier and high-electron-mobility transistor. (b) Ten qubits couple to bus resonator~R. $XY$ lines drive rotations and $Z$ lines tune qubit frequencies. Each qubit couples dispersively to its own readout resonator.}{fig:wiring}
\clearpage

\subsection{Qubit Parameters and Sideband Drives}

The ten frequency-tunable superconducting qubits on the chip couple to a bus resonator (R) with frequency $\omega_c/(2\pi)=5.796$ GHz. Q$_{1}$ through Q$_{7}$ form the register in which we prepare $|D_7^n\rangle$. Q$_{8}$ transfers excitations to R before preparation and Q$_{9}$ probes the photon number after the interaction. Q$_{10}$ is unused in the Dicke-state protocol. The energy relaxation and coherence times of R are 2.5 and $4.7~\mu$s, respectively. Table~\ref{tab:device} summarizes the ten qubits at their idle frequencies.

\begin{table}[htbp]
\centering
\caption{Idle frequencies $f_{01}$, energy relaxation times $T_1$, Ramsey coherence times $T_2^*$, and spin-echo coherence times $T_2^{\mathrm{SE}}$. The modulation frequencies $\nu_i^{(n)}$ are for preparing $|D_7^n\rangle$.}
\label{tab:device}
\renewcommand{\arraystretch}{1.15}\setlength{\tabcolsep}{4pt}
\begin{tabular*}{.92\linewidth}{@{\extracolsep{\fill}}lcccccccccc@{}}
\toprule
& Q$_{1}$ & Q$_{2}$ & Q$_{3}$ & Q$_{4}$ & Q$_{5}$ & Q$_{6}$ & Q$_{7}$ & Q$_{8}$ & Q$_{9}$ & Q$_{10}$\\
\midrule
$f_{01}$ (GHz) & 5.380 & 5.520 & 5.050 & 5.175 & 5.425 & 5.300 & 5.120 & 5.250 & 5.280 & 5.080\\
$T_1$ ($\mu$s) & 32.6 & 9.2 & 12.2 & 25.9 & 22.4 & 20.2 & 17.5 & 22.3 & 9.1 & 13.7\\
$T_2^*$ ($\mu$s) & 2.6 & 3.0 & 2.2 & 2.2 & 2.8 & 2.3 & 1.8 & 2.3 & 1.9 & 2.3\\
$T_2^{\mathrm{SE}}$ ($\mu$s) & 14.4 & 14.1 & 6.7 & 9.9 & 12.3 & 12.0 & 6.7 & 11.0 & 6.1 & 10.4\\
$\nu_i^{(2)}$ (MHz) & 130 & 250 & 140 & 175 & 275 & 340 & 205 & -- & -- & --\\
$\nu_i^{(3)}$ (MHz) & 140 & 250 & 190 & 175 & 275 & 340 & 205 & -- & -- & --\\
\bottomrule
\end{tabular*}
\end{table}

For each qubit, we extract $T_1$ from the decay of the excited-state population after a $\pi$ pulse. The decay of the fringe contrast gives $T_2^*$ in a Ramsey experiment and $T_2^{\mathrm{SE}}$ when we insert a refocusing $\pi$ pulse halfway through the delay [Figs.~\ref{fig:qubit_resonator_coherence}(a)--\ref{fig:qubit_resonator_coherence}(c)]. To measure $T_1$ and $T_2$ of R, we swap the qubit state into R at the start of the relaxation or Ramsey delay and back into the qubit for readout [Figs.~\ref{fig:qubit_resonator_coherence}(d) and~\ref{fig:qubit_resonator_coherence}(e)].

\clearpage
\suppfigure{figS2}{Relaxation and coherence of Q$_2$ and the bus resonator R. (a)--(c) Relaxation, Ramsey, and spin-echo measurements on Q$_2$. (d) Decay of a single photon in R. (e) Ramsey fringes for a superposition of the vacuum and one-photon states of R. Solid curves in (a) and (d) show fits to the population decay. Dashed curves trace the fringe envelopes.}{fig:qubit_resonator_coherence}
\FloatBarrier

Starting with R in the vacuum state, we apply a $\pi$ pulse to Q$_{8}$ and bring it into resonance with R. Each full swap takes $|e,j-1\rangle$ to $|g,j\rangle$, leaving Q$_{8}$ in its ground state for the next pulse~\cite{ref44,ref45}. The first two swaps last 12.2 and 9.0 ns. A third swap of 7.4 ns prepares three photons in R. We then turn on the seven sideband drives together. This defines the origin of the interaction time $t$ in Figs.~2(a) and 3(a) of the main text. For state characterization, we turn off the drives at $t_p=30$ ns for $n=2$ and at $t_p=30.5$ ns for $n=3$. For the emission measurements, we switch to the emission settings at $t_p$ and measure the photon number after a further interval $\tau=t-t_p$.

\clearpage

\subsection{Frequency Calibration and Compensation of Flux Crosstalk}

A pulse on the $Z$ line changes the flux through the qubit loop and hence the effective Josephson energy. During the plateau of a square pulse, the $|g\rangle\leftrightarrow|e\rangle$ transition is held at the frequency set by that bias. The overlapping $XY$ tone excites the qubit most strongly when it matches this shifted transition. Following the resonance as the pulse amplitude varies gives the tuning curve for Q$_{4}$ in Fig.~\ref{fig:zspec}. The same spectroscopy gives the tuning curves for the other driven qubits. These curves set the DC biases for the upper-sideband calibration in Sec.~\ref{sec:sideband}.

\suppfigure{figS3}{Flux-pulse calibration of Q$_{4}$. (a) Starting from $|g\rangle$, Q$_{4}$ receives a square $Z$ pulse and a simultaneous fixed-frequency $XY$ probe before readout. (b) Each row shows $P(e)$ as the probe frequency is stepped between shots at one $Z$ amplitude. The excitation peaks trace the tuning curve, with selected peaks marked by dots. Areas outside the scanned frequency windows are shown in gray.}{fig:zspec}

\clearpage
To calibrate flux crosstalk, we apply a pulse on the Q$_{9}$ flux line, which shifts the resonance of Q$_{8}$. We cancel this shift with a bias on the Q$_{8}$ line~\cite{PhysRevLett.137.150201}. Along the ridge in Fig.~\ref{fig:zcross}(b), the change in Q$_{8}$ bias per unit drive on Q$_{9}$ gives the compensation coefficient.

In a Ramsey measurement on Q$_{8}$, the Q$_{9}$ flux pulse shifts the fringe frequency from the drive-off reference of approximately 5 MHz. With compensation on Q$_{8}$, the fringe frequency returns close to the reference [Fig.~\ref{fig:zcross}(c)].

\suppfigure{figS4}{Flux crosstalk from Q$_{9}$ to Q$_{8}$. (a) The two square $Z$ pulses overlap with a probe tone at the idle frequency of Q$_{8}$. (b) For each Q$_{9}$ drive amplitude, we scan the Q$_{8}$ bias. The bright ridge marks recovery of the Q$_{8}$ resonance. Areas outside the scans are shown in gray. (c) Ramsey fringes of Q$_{8}$ with Q$_{9}$ undriven, driven, and driven with compensation on Q$_{8}$. The bias pulses are applied between the two $\pi/2$ pulses. Lines are sinusoidal fits.}{fig:zcross}

\begin{samepage}
The same calibration applies to the other drive and readout pairs. Their responses are collected in Fig.~\ref{fig:zmatrix}. In units of the local flux-pulse amplitude, let $M_{ij}$ be the response on qubit $i$ to line $j$, with $M_{ii}=1$. For an isolated pair, keeping the effective bias on qubit $i$ fixed requires a change $-M_{ij}Z_j$ on its own line. For all ten qubits, we program the $Z$-pulse amplitudes as
\begin{equation}
 \mathbf Z_{\rm cmd}(t)=M^{-1}\mathbf Z_{\rm target}(t).
 \label{eq:zresponse}
\end{equation}
\end{samepage}
Here $\mathbf Z_{\rm target}$ specifies the desired flux waveform on each qubit relative to its idle point. Multiplication by the inverse accounts for the response of every qubit to the compensating pulses themselves. Thus a line can carry a correction even when the desired excursion of its qubit is zero.

\suppfigure{figS5}{Flux-response matrix used in the Dicke experiments. Each square gives the response of the row qubit to a pulse on the column line, relative to the response to its own line. Colors give the signed percentage, with the local responses on the diagonal shown in gray.}{fig:zmatrix}

\clearpage
\section{Sideband Coupling and Calibration}
\label{sec:sideband}

Each of the seven test qubits has a bare exchange coupling $\lambda_{{\rm bare},i}/(2\pi)\sim 20$ MHz to R. We use flux modulation to activate qubit--resonator sideband exchange~\cite{PhysRevA.86.022305,PhysRevB.87.220505}, as in Refs.~\cite{PhysRevLett.131.113601,PhysRevLett.137.150201}. Each qubit is biased below the resonator frequency, with its first upper sideband tuned into resonance. For qubit $i$, let $\sigma_i^+=|e\rangle_i\langle g|$ and $\sigma_i^-=(\sigma_i^+)^\dagger$. Then $J_\pm=\sum_i\sigma_i^\pm$ are the collective operators in Eq.~(1) of the main text. The Hamiltonian for one qubit coupled to R is
\begin{equation}
 H_i(t)/\hbar=\omega_c a^\dagger a+\omega_i(t)\sigma_i^+\sigma_i^-
 +\lambda_{{\rm bare},i}\bigl(a\sigma_i^++a^\dagger\sigma_i^-\bigr).
\end{equation}
During the pulse, we write $\omega_i(t)=\bar\omega_i+\epsilon_i\cos(\omega_{d,i}t+\phi_i)$, where $\bar\omega_i$ is the mean transition frequency, $\epsilon_i$ is the frequency modulation amplitude, and $\omega_{d,i}=2\pi\nu_i^{(n)}$ for the preparation of $|D_7^n\rangle$. In the interaction picture defined by the two free terms, $a$ acquires the factor $e^{-i\omega_ct}$ and $\sigma_i^+$ acquires $e^{i\int_0^t\omega_i(t')\,dt'}$. The phase of their product is therefore
\begin{equation}
 \int_0^t [\omega_i(t')-\omega_c]\,dt'
 =(\bar\omega_i-\omega_c)t
 +\xi_i\bigl[\sin(\omega_{d,i}t+\phi_i)-\sin\phi_i\bigr],
 \qquad \xi_i=\epsilon_i/\omega_{d,i}.
\end{equation}
The constant phase $-\xi_i\sin\phi_i$ is absorbed into the qubit phase reference. The Jacobi--Anger expansion of the remaining phase factor gives
\begin{equation}
 e^{i(\bar\omega_i-\omega_c)t}e^{i\xi_i\sin(\omega_{d,i}t+\phi_i)}
 =\sum_{\ell=-\infty}^{\infty}J_\ell(\xi_i)
 e^{i(\bar\omega_i+\ell\omega_{d,i}-\omega_c)t+i\ell\phi_i}.
\end{equation}
The $\ell$th term rotates at $\bar\omega_i+\ell\omega_{d,i}-\omega_c$. Setting $\bar\omega_i+\omega_{d,i}=\omega_c$ makes the first upper sideband ($\ell=1$) stationary. The other terms rotate at nonzero multiples of $\omega_{d,i}$. When these frequencies are large compared with the exchange rates, the terms average out over the exchange time. In this rotating-wave approximation, the resonant term and its Hermitian conjugate give
\begin{equation}
 H_{{\rm sb},i}/\hbar=\lambda_{{\rm bare},i}J_1(\xi_i)
 \bigl(e^{i\phi_i}a\sigma_i^++e^{-i\phi_i}a^\dagger\sigma_i^-\bigr).
\end{equation}
The exchange magnitude is thus $\lambda_i=\lambda_{{\rm bare},i}|J_1(\xi_i)|$. With local qubit phases chosen to make the couplings positive, the common-coupling limit $\lambda_i=\lambda$ gives Eq.~(1) of the main text. The different $\nu_i^{(n)}$ in Table~\ref{tab:device} allow the seven qubits to remain at distinct mean frequencies while their upper sidebands all exchange excitations with R.

\clearpage
We calibrate one qubit at a time, locating the resonant setpoint by maximizing photon transfer from R to the qubit at a fixed pulse duration. Figure~\ref{fig:sideband} shows this for Q$_{3}$ in the preparations of $|D_7^2\rangle$ and $|D_7^3\rangle$, with the modulation frequency chosen for the mean qubit frequency of each sequence.

At resonance, the matrix element between $|g,2\rangle$ and $|e,1\rangle$ is $\hbar\sqrt{2}\lambda_i$. Starting in $|g,2\rangle$, the ideal excitation probability after a Floquet pulse of duration $t_{\rm F}$ is $\sin^2(\sqrt{2}\lambda_i t_{\rm F})$. We tune the modulation amplitude to reach the target oscillation frequency. A population oscillation of 10 MHz corresponds to $\lambda_i/(2\pi)=10/(2\sqrt{2})~{\rm MHz}\simeq3.54$ MHz, the common nominal value in Eq.~(1) of the main text. We calibrate the other Dicke qubits with the same setpoint and pulse-duration scans.

\suppfigure{figS6}{Calibration of sideband exchange on Q$_{3}$. (a) Both settings start with Q$_{3}$ in $|g\rangle$ and two photons in R. A Floquet pulse on the $Z$ line precedes readout. (b) Excitation probability after a 50 ns pulse versus offset from each working point, located at the peak. (c) Excitation versus pulse duration at the peaks in (b). Curves are damped sinusoidal fits.}{fig:sideband}

\FloatBarrier

\section{Joint Qubit--Resonator Population Measurement}
\label{sec:joint}

\subsection{Qubit Readout}

The dispersive shift makes the microwave response of each readout resonator depend on the qubit state~\cite{RevModPhys.93.025005}. We repeatedly read out $|g\rangle$ and $|e\rangle$, preparing $|e\rangle$ with a $\pi$ pulse. The integrated I/Q signals form two clusters [Figs.~\ref{fig:f01}(a) and~\ref{fig:f01}(b)].

We project each shot onto the line joining the cluster centers and use a threshold to assign 0 or 1. The fractions of correctly assigned shots define $F_{0,i}$ for $|g\rangle$ and $F_{1,i}$ for $|e\rangle$. The tails across the threshold give the error probabilities~\cite{PhysRevApplied.7.054020}, and the difference of the two cumulative distributions gives the visibility $F_{0,i}+F_{1,i}-1$ [Figs.~\ref{fig:f01}(c) and~\ref{fig:f01}(d)]. The imperfect discrimination between the two qubit states does not necessarily reflect imperfections in state preparation, as the readout itself is subject to finite signal-to-noise ratios and qubit relaxation during measurement. We use the calibrated assignment probabilities to construct the matrix $A_i$ that maps the qubit populations to the observed populations,
\begin{equation}
 \begin{pmatrix}p^{\rm obs}_0\\ p^{\rm obs}_1\end{pmatrix}
 = A_i\begin{pmatrix}p_0\\p_1\end{pmatrix},\qquad
 A_i=\begin{pmatrix}F_{0,i}&1-F_{1,i}\\1-F_{0,i}&F_{1,i}\end{pmatrix}.
 \label{eq:assignment}
\end{equation}
\suppfigure{figS7}{Dispersive readout calibration. (a) The $\pi$ pulse prepares the excited-state reference before readout. (b) Single-shot I/Q signals for Q$_{7}$ prepared in $|g\rangle$ or $|e\rangle$. Circles mark the reference centers and the dashed line separates the two assignments. (c) Histograms of the signals projected along the line joining the centers. The dashed line marks the assignment threshold, and the darker areas show the misassigned tails. (d) Visibility versus threshold, obtained from the difference of the two cumulative distributions. The black dot marks the visibility at the threshold in (c). (e) Ground- and excited-state assignment probabilities $F_{0,i}$ and $F_{1,i}$ for the seven Dicke qubits.}{fig:f01}

For the register, $A=\bigotimes_{i=1}^7 A_i$ gives the probability $A_{cb}$ of reporting $c$ for basis state $|b\rangle$~\cite{Bravyi2021}. We correct the bit-string probabilities before grouping them by excitation number. For the probe, the assignment probabilities enter the count model directly.

\subsection{Photon-Number Probe and Joint Populations}

To find the photon-number distribution at a chosen collective interaction time $t$, we vary the resonant exchange duration $s$ of the probe Q$_{9}$. The Rabi frequency of Q$_{9}$ depends on the photon number in R~\cite{ref44}. We extract the photon-number distribution by fitting the measured Rabi oscillations~\cite{PhysRevLett.131.113601,PhysRevLett.137.150201}. For $j>0$ the resonant pulse couples $|g,j\rangle$ and $|e,j-1\rangle$. The excitation probability starting in $|g,j\rangle$ is $K_j(s)=\sin^2(g_{\rm p}\sqrt{j}\,s)$, with oscillation frequency $2g_{\rm p}\sqrt{j}$ in angular units. For $j=0$ a ground-state probe stays in its ground state. An initially excited probe couples $|e,j\rangle$ to $|g,j+1\rangle$ and stays excited with probability $1-K_{j+1}(s)$.

\newpage
The probe has a small initial excited-state population $e_0$, determined from the assignment-corrected probe readout at $s=0$. For a probe pulse of duration $s>0$, we include a timing offset $\delta s$ in the effective exchange time $s_{\rm eff}=s+\delta s$. For $s=0$, we set $s_{\rm eff}=0$. With $j$ photons initially in R, the probability of finding the probe excited after the pulse is
\begin{equation}
 h_j(s)=(1-e_0)K_j(s_{\rm eff})+e_0[1-K_{j+1}(s_{\rm eff})].
 \label{eq:probekernel}
\end{equation}
Applying the readout matrix of Q$_{9}$ in Eq.~\eqref{eq:assignment} to $(1-h_j,h_j)^{\rm T}$ gives the probability $B_{u j}(s)$ of obtaining the measurement outcome $u=0$ or $1$.

\suppfigure{figS8}{Probe readout of the cavity photon number. (a) The collective drives act for time $t$. A subsequent $Z$ pulse couples Q$_{9}$ resonantly to R for time $s$, followed by readout of the probe and the seven Dicke qubits. (b) and (c) Probe excitation versus $s$ just after loading two and three photons, respectively ($t=0$). The two photon numbers give different oscillation periods. Dashed curves show the probe marginals of the fits to the joint counts.}{fig:probe}

\newpage
For each collective interaction time we scan $s$ from 0 to 100 ns in 2 ns steps with 3600 shots per step. Let $p_{j,b}$ denote the population with $j$ photons and register string $b$ at the start of the probe pulse. The observed counts $N_{s,u,c}$ have probabilities
\begin{equation}
 q_{s,u,c}=\sum_{j,b} B_{u j}(s) A_{cb}p_{j,b}.
 \label{eq:probejoint}
\end{equation}
Summing this expression over $c$ gives the probe marginal measured in Fig.~\ref{fig:probe}. Retaining $c$ in the fit associates each photon-number contribution with the corresponding populations of the register. We maximize the multinomial log likelihood $\sum_{s,u,c}N_{s,u,c}\log q_{s,u,c}$ subject to $p_{j,b}\geq0$, $\sum_{j,b}p_{j,b}=1$, and $j+|b|\leq n$.

The plotted population $P_{j,k}$ sums $p_{j,b}$ over all strings of weight $|b|=k$. When $k=n$, the cavity must be empty within the fit basis. We therefore fix $P_{0,n}$ from the assignment-corrected register population at zero probe duration. We repeat each probe scan ten times and report the mean and sample standard deviation. Before collective exchange we obtain $P_{2,0}=0.88\pm0.02$ and $P_{3,0}=0.82\pm0.01$. At the preparation times the populations are $P_{0,2}=0.86\pm0.03$ and $P_{0,3}=0.80\pm0.02$.

\FloatBarrier

\section{Multiqubit State Tomography and Pairwise Concurrence}
\label{sec:tomo}

\subsection{Measurement Settings and Matrix Elements}

At $t_p$ we switch off the sideband drives and apply single-qubit rotations before measuring the seven qubits. Write $b=b_1\cdots b_7$ in the order Q$_{1}$ through Q$_{7}$, with 0 denoting $|g\rangle$ and 1 denoting $|e\rangle$. The target block $\rho_n$ contains all matrix elements between strings with $|b|=n$. It is a $21\times21$ matrix for $n=2$ and a $35\times35$ matrix for $n=3$. We measure each element of the block, including coherences between configurations in which more than one excitation has moved. Its trace is the measured probability of finding $n$ excited qubits.

To obtain a matrix element $\langle b|\rho|c\rangle$, we expand $|c\rangle\langle b|$ as a product of single-qubit operators~\cite{Guta2020}. On a bit where $b$ and $c$ agree the factor is the projector $P_0=(I+Z)/2$ or $P_1=(I-Z)/2$. On a bit where they differ it is $|0\rangle\langle1|=(X+iY)/2$ or its adjoint. We acquire all combinations of $X$ and $Y$ on the differing bits and measure $Z$ on the others. In this convention a positive $\pi/2$ rotation about $X$ followed by $Z$ readout measures $Y$. A positive $\pi/2$ rotation about $Y$ measures $-X$. We include the corresponding minus sign for each $X$ in forming the correlators.

\newpage
Moving $r$ excitations between two configurations changes $2r$ bits. For those bits there are $2^{2r}$ choices of measurement axes. Counting each distinct seven-qubit setting once gives
\begin{equation}
 N_{\rm set}(n)=\sum_{r=0}^{n}\binom{7}{2r}2^{2r}, \qquad n=2,3 .
\end{equation}
The two-excitation reconstruction uses 645 settings, including the all-$Z$ setting for the populations. The three-excitation reconstruction adds the settings with six transverse axes, bringing the total to 1093.

As an example, consider $\langle1100000|\rho|1010000\rangle$. The first qubit is excited in both configurations, the last four are in their ground states, and the second excitation changes places between Q$_{2}$ and Q$_{3}$. With $\mathcal P=P_1^{(1)}P_0^{(4)}P_0^{(5)}P_0^{(6)}P_0^{(7)}$, the matrix element is
\begin{equation}
 \frac14\left\langle\mathcal P
 \left[X_2X_3+Y_2Y_3+i(Y_2X_3-X_2Y_3)\right]\right\rangle .
 \label{eq:tomoexample}
\end{equation}
Four settings supply the joint parity of Q$_{2}$ and Q$_{3}$ with $Z$ readout on all five common bits. The relative sign of the two cross terms follows from expanding $|1010000\rangle\langle1100000|$. Interchanging the two strings gives the complex conjugate.

Each setting gives 128 joint probabilities. Consider $\langle X_2X_3\rangle$ in the expansion of Eq.~\eqref{eq:tomoexample}. We rotate Q$_2$ and Q$_3$ by $\pi/2$ about $Y$ and read out the other five qubits without rotation. We group the corrected probabilities by the outcomes $00$, $01$, $10$, and $11$ of Q$_2$ and Q$_3$. Summing the 32 probabilities in each group gives $p_{00}$, $p_{01}$, $p_{10}$, and $p_{11}$, respectively. We then obtain \mbox{$\langle X_2X_3\rangle=p_{00}+p_{11}-p_{01}-p_{10}$}.

The rotations on the other five qubits can vary because we sum over their outcomes. Of the 645 two-excitation settings, 41 use this rotation on both Q$_2$ and Q$_3$. We evaluate $\langle X_2X_3\rangle$ in each and take the arithmetic mean of the 41 values.

\subsection{Positivity and Local Phases}

Finite sampling of different Pauli correlators can cause the linear estimate to have small negative eigenvalues. We take the Hermitian part $\rho_n^{\rm lin}$ of the estimate and diagonalize it as $\rho_n^{\rm lin}=V_{\mathrm{eig}}\,{\rm diag}(d_a)V_{\mathrm{eig}}^\dagger$. Both measured traces $p_n^{\rm tomo}={\rm Tr}\,\rho_n^{\rm lin}$ lie between zero and one. We take the positive semidefinite matrix nearest to $\rho_n^{\rm lin}$ in Frobenius norm with trace $p_n^{\rm tomo}$~\cite{Smolin2012}. The eigenvectors are those of $\rho_n^{\rm lin}$, and the eigenvalues solve a least-squares problem with a fixed sum,
\begin{equation}
 \min_{x_a\geq0,\;\sum_a x_a=p_n^{\rm tomo}}\sum_a (x_a-d_a)^2,\qquad
 x_a=\max(d_a-\eta,0).
 \label{eq:traceprojection}
\end{equation}
\newpage
The common shift $\eta$ is chosen so that the retained eigenvalues sum to $p_n^{\rm tomo}$. This projection onto the simplex redistributes the weight needed to remove negative eigenvalues while preserving the measured population of the sector. Figure~\ref{fig:tomopsd} shows its effect on the subleading eigenvalues for both preparations.

\suppfigure{figS9}{Eigenvalues of the linearly reconstructed blocks and of their fixed-trace positive semidefinite (PSD) projections for (a) two and (b) three excitations. Eigenvalues are ordered from largest to smallest. Each panel starts at the second eigenvalue to resolve the spectrum near zero.}{fig:tomopsd}

\FloatBarrier
\linespread{1.30}\selectfont The relative phases of the exchange coupling and the rotation pulses can differ from qubit to qubit. In the tomography we align the local phase references numerically. A local $Z$ rotation on each qubit gives $U_{\boldsymbol\alpha}|b\rangle=\exp(i\sum_i b_i\alpha_i)|b\rangle$, up to a common phase. Write $\rho_n^{(+)}=V_{\mathrm{eig}}\,{\rm diag}(x_a)V_{\mathrm{eig}}^\dagger$ for the projected block and $\rho_n=U_{\boldsymbol\alpha}\rho_n^{(+)}U_{\boldsymbol\alpha}^\dagger$ for the aligned block. We choose the angles to maximize the overlap with the symmetric Dicke state,
\begin{equation}
 \mathcal F_n=
 \frac{1}{\binom{7}{n}}
 \sum_{|b|=|c|=n}e^{i\sum_i(b_i-c_i)\alpha_i}
             \left(\rho_n^{(+)}\right)_{bc}.
 \label{eq:localalignment}
\end{equation}
A common shift of all seven angles cancels because both strings have $n$ excitations. We fix the phase of Q$_{7}$ and vary the remaining six angles. Each angle acts on every matrix element involving that qubit. The transformation preserves all populations and coherence magnitudes. After alignment, the coherences in both blocks are predominantly real and positive, with small residual imaginary parts [Figs.~\ref{fig:align}(b) and~\ref{fig:align}(c)].

\suppfigure{figS10}{Local phase alignment of the reconstructed blocks. (a) When measuring a coherence, the rotation pulses select a transverse readout axis on the qubits whose occupations change between the two configurations. The remaining qubits are measured directly in the computational basis. (b) and (c) Two- and three-excitation blocks, respectively. Here, $\rho_{ij}=\langle i|\rho|j\rangle$, where $i$ and $j$ index the computational basis states in the corresponding excitation subspace. The left two columns show the real parts before and after numerical local $Z$ rotations, and the right two show the corresponding imaginary parts. The strings are sorted by binary value, with bit positions in the order Q$_{1}$ through Q$_{7}$.}{fig:align}

Figures~2(b) and 3(b) of the main text show the aligned blocks $\rho_2$ and $\rho_3$. Using the original traces of these blocks in Eq.~\eqref{eq:localalignment}, we obtain the Dicke-state fidelities $\mathcal F_2=0.85$ and $\mathcal F_3=0.74$.

\clearpage
\subsection{Two-Qubit Reduced States}

To calculate the pairwise concurrence, we first normalize the $n$-excitation block $\rho_n$ by its trace $p_n^{\rm tomo}=\mathrm{Tr}(\rho_n)$. For each pair $(a,b)$, we then trace out the other five qubits to obtain $\rho^{(ab)}$. For pair configurations $u,v\in\{gg,ge,eg,ee\}$, this amounts to summing the matrix elements $\langle u,d|\rho_n|v,d\rangle/p_n^{\rm tomo}$ over strings $d$ of the discarded qubits, with the bits placed in their original positions. The same $d$ must appear on both sides of a surviving matrix element. In a fixed-excitation block this leaves just one possible pair coherence, between $|ge\rangle$ and $|eg\rangle$. The concurrence is~\cite{Wootters1998}
\begin{equation}
 \mathcal C_{ab}=2\max\!\left\{0,\,
 |(\rho^{(ab)})_{ge,eg}|-
 \sqrt{(\rho^{(ab)})_{gg,gg}(\rho^{(ab)})_{ee,ee}}\right\}.
\end{equation}
A local $Z$ rotation changes the phase of the pair coherence while preserving its magnitude and the populations in this expression. Figure~\ref{fig:pairs} gives the concurrences for the 21 pairs in each normalized block.

\suppfigure{figS11}{Pairwise concurrence in the normalized (a) two-excitation and (b) three-excitation blocks. Both panels use the same color scale.}{fig:pairs}

\FloatBarrier

\section{Reconstruction of 7-qubit Wigner functions}
\label{sec:wigner}

\subsection{Setting the Relative Phases of the Rotation Pulses}

To sample the spin Wigner function at $(\theta,\varphi)$, we rotate the measurement axis of each qubit to the same direction and read out the seven qubits together~\cite{PhysRevA.49.4101,PhysRevLett.134.150406}.
At the equator, the measurement operator is $\sigma_\varphi=X\cos\varphi+Y\sin\varphi$. The prepared state may carry relative phases arising from local phase offsets on individual qubits. Returning the qubits to their idle frequencies after state preparation can introduce additional dynamical phases relative to the microwave references. We compensate for these offsets by adjusting the phases of the rotation pulses. This procedure is equivalent to local $Z$ rotations on the qubits. We use the coherence between excitation configurations of the prepared state to align the local measurement axes.

Consider two qubits, Q$_{i}$ and Q$_{j}$, and denote by $r$ a computational-basis configuration of the remaining qubits. An excitation on Q$_{i}$ and an excitation on Q$_{j}$ can interfere when the rest of the system is in the same configuration. Summing the corresponding matrix elements over $r$ gives the exchange coherence
\begin{equation}
 C_{ij}=\sum_r\langle eg,r|\rho|ge,r\rangle
       =\langle eg|\rho^{(ij)}|ge\rangle,
\end{equation}
where $\rho^{(ij)}$ is the reduced density matrix of the two qubits. The two configurations differ only in the location of one excitation, so this coherence probes their relative phase.

Equatorial correlations yield the exchange coherence [Figs.~\ref{fig:wigphase}(a) and~\ref{fig:wigphase}(b)]. With $|g\rangle=|0\rangle$ and $|e\rangle=|1\rangle$, the combination $(X+iY)/2=|g\rangle\langle e|$ lowers an excitation, while $(X-iY)/2=|e\rangle\langle g|$ raises one. Their product on different qubits exchanges an excitation between them, giving the operator identity
\begin{equation}
 \frac{(X_i+iY_i)(X_j-iY_j)}{4}=|ge\rangle\langle eg|_{ij}.
\end{equation}
Taking its expectation value, with Q$_{7}$ chosen as the reference, yields
\begin{equation}
 C_{i7}=\frac{1}{4}\big[\langle X_iX_7\rangle+\langle Y_iY_7\rangle+i(\langle Y_iX_7\rangle-\langle X_iY_7\rangle)\big].
 \label{eq:pairref}
\end{equation}
The equal-axis correlations give the real part of $C_{i7}$, and the crossed-axis correlations give its imaginary part. The combinations isolate the exchange coherence from the coherence between $|gg\rangle$ and $|ee\rangle$.

\suppfigure{figS12}{Phase calibration for collective rotations. (a) Four settings probe all six pairs with Q$_7$ as the reference. The highlighted pair exemplifies the extraction of $C_{37}$. (b) The pair correlations isolate the exchange coherence $C_{i7}=\langle eg|\rho^{(i7)}|ge\rangle$ of the two-qubit reduced density matrix. (c) Experimental sequence for measuring the pair correlations after Dicke-state preparation. (d) and (e) Initial phase corrections (circles) and residual phases after compensation (diamonds) for the two- and three-excitation preparations, respectively.}{fig:wigphase}

The phase of the exchange coherence can be aligned by rotating the local measurement axes. Under a rotation of the equatorial axes of qubit Q$_{k}$ by $\beta_k$, the operator $X_k+iY_k$ transforms into $e^{-i\beta_k}(X_k+iY_k)$. Consequently,
\begin{equation}
 C_{ij}'=e^{-i(\beta_i-\beta_j)}C_{ij}.
\end{equation}
This relation follows from the transformation of the measurement operators and holds for an arbitrary multiqubit state. With $\beta_7=0$, choosing $\beta_i=\arg C_{i7}$ makes all six reference coherences real and nonnegative, $C_{i7}'=|C_{i7}|$, without changing their magnitudes. If $C_{i7}=0$, this condition leaves $\beta_i$ undetermined. For an ideal $N$-qubit Dicke state with $n$ excitations and local excitation phases $\alpha_k$, each of the $\binom{N-2}{n-1}$ configurations of the remaining qubits contributes the same phase $\alpha_i-\alpha_j$, giving
\begin{equation}
 C_{ij}=\frac{n(N-n)}{N(N-1)}e^{i(\alpha_i-\alpha_j)}.
\end{equation}
Thus, the phase of the exchange coherence directly identifies the relative local phase in a Dicke state subject to local phase offsets.

Experimentally, we determine the offsets for the two- and three-excitation preparations separately. After preparing the Dicke state, we measure four settings, $XX$, $YX$, $XY$, and $YY$, where the first letter denotes the measurement axis on Q$_{1}$ through Q$_{6}$ and the second denotes that on Q$_{7}$ [Fig.~\ref{fig:wigphase}(c)]. For each setting, we repeat the measurement three times and combine the assignment-corrected pair parities, obtaining all six reference-pair correlations. We then program the rotation pulse on Q$_{i}$ at phase $\varphi-\pi/2+\beta_i$. Once the pulses are set, we repeat the four measurements. As shown in Figs.~\ref{fig:wigphase}(d) and~\ref{fig:wigphase}(e), the residual phases are close to zero for both preparations, establishing the relative phase reference for the collective rotations.

\FloatBarrier
\subsection{Spin-Projection Probabilities and Negative Volume}

After applying $U^\dagger(\theta,\varphi)$ as defined in the main text, we invert the assignment matrix for the joint histogram and sum the corrected populations over all strings with the same excitation count $k$. Denote these probabilities by $p_k(\theta,\varphi)$. Each scan has 21 polar angles from 0 to $\pi$ and 32 azimuths at each interior angle. A single direction suffices at each pole, giving $19\times32+2=610$ directions. We average two scans with 3600 shots per direction in each scan.

The convention for the collective spin in the main text gives $m=k-J$, $J=7/2$. We use the all-ground state as the north-pole reference in the angular kernel, for which the magnetic label is $-m=J-k$. In terms of the north-pole weights the Wigner function is~\cite{PhysRevA.49.4101}
\begin{align}
 \mathcal W(\theta,\varphi)&=\sum_{k=0}^{7}w_k\,p_k(\theta,\varphi),\label{eq:wignerfunction}\\
 w_k&=\sum_{\ell=0}^{2J}\frac{2\ell+1}{\sqrt{4\pi(2J+1)}}
       \langle J,-m;\ell,0|J,-m\rangle .
 \label{eq:wignerweights}
\end{align}
Here, $\langle J,-m;\ell,0|J,-m\rangle$ is a Clebsch--Gordan coefficient, and $\ell$ denotes the rank of the spherical tensor. A measurement of $k$ resolves the spin projection along the chosen axis. It includes every qubit configuration with that projection, so any lower-total-spin component with the same $k$ also receives the weight $w_k$. The data shown in Figs.~2(c) and 3(c) of the main text use the measured values of $\mathcal W$ on this scale. For the two-excitation state the values at $\theta=27^\circ$ and $36^\circ$ are negative at every sampled azimuth.

For the negative volume~\cite{ref51,Davis2021} we give each sampled direction its solid angle. If $\theta_-$ and $\theta_+$ are the midpoints between an interior ring and its two neighbors, its area per azimuth is $(2\pi/32)(\cos\theta_--\cos\theta_+)$. Each pole takes the full cap bounded by its neighboring midpoint. With these weights $\Delta\Omega_l$ the measured negative volumes are
\begin{equation}
 V=\frac{\sum_l \Delta\Omega_l\max[-\mathcal W_l,0]}
         {\sum_l \Delta\Omega_l \mathcal W_l}
 =\begin{cases}0.357 & (n=2),\\0.438 & (n=3).\end{cases}
\end{equation}
Counterintuitively, at finite $J>0$, small negative fringes can appear in the Wigner function of a spin coherent state~\cite{Davis2023SpinCoherent}. Consider two coherent states pointing in opposite directions. Since the states are orthogonal, the integral of the product of their Wigner functions over the sphere is zero. However, each function is a finite sum of spherical harmonics and cannot vanish over an open region. Their distributions therefore necessarily overlap. If both functions were everywhere nonnegative, the integral would be positive. Since the two functions differ only by a rotation, both must take negative values.

For the seven-qubit coherent state $|g\rangle^{\otimes 7}$, a collective $\pi$ rotation excites all seven qubits. At the south pole, Eq.~\eqref{eq:wignerfunction} gives a small negative value, \mbox{$\mathcal W_{\mathrm{coh}}(\pi)=w_7\simeq-2.53\times10^{-3}$}. The negative volume over the sphere is $V_{\mathrm{coh}}\simeq1.74\times10^{-3}$, more than two orders of magnitude smaller than those measured for the two- and three-excitation Dicke states. This finite-$J$ effect thus has a negligible impact on the assessment of nonclassicality from the measured negative volumes in the main text.

\FloatBarrier
\clearpage\linespread{1.23}\selectfont
\section{Cooperatively Accelerated 2- and 3-photon Emission}
\label{sec:emission}

We follow the return of excitations to R by measuring the mean photon number, $\langle a^\dagger a\rangle=\sum_{j,k}jP_{j,k}$, at successive emission times $\tau$. For a Dicke preparation, all seven qubits take part in the emission and $\tau$ starts at the end of preparation. For the product-state controls the resonator starts in vacuum. We excite Q$_{2}$ and Q$_{5}$ for $|ee\rangle$, or Q$_{2}$, Q$_{6}$, and Q$_{7}$ for $|eee\rangle$. Only the selected qubits are coupled to R during the control experiment and the start of their sideband pulses defines $\tau=0$. Table~\ref{tab:emission} summarizes the measured peaks in Fig.~4 of the main text.

\begin{table}[htbp]
\centering
\caption{First measured peak of the mean cavity photon number. The peak time $\tau_{\mathrm{pk}}$ is measured from the onset of emission for each state.}
\label{tab:emission}
\renewcommand{\arraystretch}{1.10}\setlength{\tabcolsep}{12pt}
\begin{tabular*}{.92\linewidth}{@{\hspace{10pt}\extracolsep{\fill}}c c c@{\hspace{10pt}}}
\toprule
Initial qubit state & {$\tau_{\mathrm{pk}}$ (ns)} & {$\langle a^\dagger a\rangle_{\mathrm{pk}}$}\\
\midrule
$|D_7^2\rangle$ & 28 & 1.63\\
$|ee\rangle$ & 60 & 1.67\\
$|D_7^3\rangle$ & 29.5 & 2.07\\
$|eee\rangle$ & 55 & 2.34\\
\bottomrule
\end{tabular*}
\end{table}

For ideal resonant exchange, the collective lowering operator connects $|D_7^k\rangle$ to $|D_7^{k-1}\rangle$ with matrix element $\sqrt{k(8-k)}$. Creating a photon in R gives a further factor $\sqrt{j+1}$ when R contains $j$ photons. Starting with $|D_7^2\rangle|0\rangle$, the accessible states, in order, are $|D_7^2\rangle|0\rangle$, $|D_7^1\rangle|1\rangle$, and $|D_7^0\rangle|2\rangle$. The interaction in this basis is~\cite{PhysRev.170.379}
\begin{equation}
 H/\hbar=\begin{pmatrix}0&u&0\\u&0&v\\0&v&0\end{pmatrix},\qquad
 u=\sqrt{12}\lambda,\qquad v=\sqrt{14}\lambda .
\end{equation}
The eigenfrequencies are $0,\pm\Omega_{\rm em}$, with $\Omega_{\rm em}=\sqrt{u^2+v^2}=\sqrt{26}\lambda$. Since $(H/\hbar)^3=\Omega_{\rm em}^2(H/\hbar)$, the amplitude connecting the two endpoints is $uv[\cos(\Omega_{\rm em}\tau)-1]/\Omega_{\rm em}^2$. The two-photon population therefore follows
\begin{equation}
 P_{2,0}(\tau)=\frac{168}{26^2}\left[1-\cos(\sqrt{26}\lambda\tau)\right]^2 .
 \label{eq:twoemission}
\end{equation}
The first maximum of $P_{2,0}$ is $168/169$ and occurs at $\tau=\pi/(\sqrt{26}\lambda)\simeq27.7$ ns for the nominal coupling.

For three excitations, the same calculation uses four states, from zero to three photons. In $H/\hbar$ the coupling between the $j$- and $(j+1)$-photon states is $\lambda\sqrt{(j+1)(3-j)(N-2+j)}$. We take $N=7$ for $|D_7^3\rangle$ and $N=3$ for $|eee\rangle$, where only the three excited qubits couple to R. The ideal first peaks of $P_{3,0}$ are 0.98 and 0.80, respectively. The measured peaks are $0.43$ and $0.66$.

\clearpage
\linespread{1.30}\selectfont
\section{Numerical Simulations}
\label{sec:simulation}

\subsection{Preparation and Emission}

The same exchange interaction transfers excitations out of the bus resonator R during preparation and back into R during emission. At $t_p$, we switch to the emission parameters and continue the evolution from the prepared state. For the $|ee\rangle$ and $|eee\rangle$ controls in Fig.~4 of the main text, the simulations use the measured initial qubit populations. R starts in vacuum and only the selected qubits exchange excitations with it.

In the frame rotating at $\omega_c$, the first-sideband Hamiltonian is
\begin{equation}
 H/\hbar=\sum_i\left[\Delta_i n_i+
        \lambda_i(e^{-i\vartheta}a^\dagger\sigma_i^-+
                   e^{i\vartheta}a\sigma_i^+)\right].
 \label{eq:simham}
\end{equation}
Here $n_i=\sigma_i^+\sigma_i^-$, $\Delta_i$ is the detuning of the first sideband from R, and $\vartheta$ is the exchange phase. The couplings $\lambda_i$ are calibrated as in Sec.~\ref{sec:sideband}.

We use \texttt{mesolve} in QuTiP~\cite{Lambert2026QuTiP5} to solve the master equation with energy relaxation and dephasing,
\begin{equation}
 \dot\rho=-i[H/\hbar,\rho]+\sum_\mu\left(
  T_{1,\mu}^{-1}\mathcal D[c_\mu]\rho+
  2T_{\phi,\mu}^{-1}\mathcal D[c_\mu^\dagger c_\mu]\rho\right),
 \label{eq:simlindblad}
\end{equation}
where $c_\mu=a$ for R and $c_\mu=\sigma_i^-$ for qubit $i$. We use $\mathcal D[L]\rho=L\rho L^\dagger-\{L^\dagger L,\rho\}/2$ and $T_{\phi,\mu}^{-1}=T_{2,\mu}^{-1}-(2T_{1,\mu})^{-1}$. We obtain the dissipative rates from the measured values in Sec.~\ref{sec:device}, taking $T_{2,i}$ to be the idle-point Ramsey $T_2^*$.

\subsection{Errors in Preparation and Emission}

The measured preparation curves in Figs.~\ref{fig:simcomparison}(a) and~\ref{fig:simcomparison}(c) reach lower $P_{0,n}$ than ideal Dicke-state preparation, particularly for $|D_7^3\rangle$. For ideal preparation, we evolve an $n$-photon Fock state in R with all qubits in their ground states, using equal resonant couplings and zero dissipation. Using the measured photon-number distribution reduces the number of excitations available for transfer and gives the largest drop in the maximum Dicke fidelity (Table~\ref{tab:preparation_fidelity}).

Starting from the measured initial state, we evolve with the calibrated sideband couplings and include the dissipative terms in Eq.~\eqref{eq:simlindblad}. Relaxation removes excitations, and dephasing weakens coherence between the qubit configurations that form the Dicke state. We then use the measured dynamics to refine the couplings $\lambda_i$, detunings $\Delta_i$, and exchange phase $\vartheta$ in Eq.~\eqref{eq:simham}. The fidelity compares the reduced seven-qubit state with the ideal Dicke state after local $Z$ alignment.

\newpage
In Figs.~\ref{fig:simcomparison}(b) and~\ref{fig:simcomparison}(d), the first maximum of $\langle a^\dagger a\rangle$ measures how much excitation returns to R. The first row of Table~\ref{tab:simcomparison} is obtained by diagonalizing the ideal exchange Hamiltonian and evolving from $|D_7^n\rangle$ with R in vacuum. The measured initial state and dissipation reduce the first peak. With the refined parameters, the first peak is closer to the measured value. The resulting simulations give the dashed lines in Figs.~2(a), 3(a), and 4 of the main text.

\begin{table}[htbp]
\centering\renewcommand{\arraystretch}{1.15}
\caption{Peak simulated fidelity during preparation and fidelity measured by tomography at $t_p$, both after local $Z$ alignment. Each model includes all error sources from the preceding row.}
\label{tab:preparation_fidelity}
\setlength{\tabcolsep}{10pt}
\vspace{4pt}\begin{tabular}{lcc}
\toprule
\makebox[.59\linewidth]{} & \makebox[\dimexpr .175\linewidth-3\tabcolsep\relax]{$|D_7^2\rangle$} & \makebox[\dimexpr .175\linewidth-3\tabcolsep\relax]{$|D_7^3\rangle$}\\
\midrule
Ideal Dicke-state preparation & 0.99 & 0.98\\
\rowcolor[rgb]{0.98,0.90,0.90}[\tabcolsep][\tabcolsep] $+$ Measured initial state & 0.88 & 0.80\\
$+$ Dissipation & 0.85 & 0.77\\
$+$ Refined couplings, detunings \& exchange phase & 0.85 & 0.76\\
\midrule
Tomography at $t_p$ & 0.85 & 0.74\\
\bottomrule
\end{tabular}
\par\vspace{1.2em}
\caption{First emission peak of the mean cavity photon number $\langle a^\dagger a\rangle$. The first row starts with an ideal Dicke state and R in vacuum. The subsequent simulations start at preparation and carry the state at $t_p$ into emission. Each successive simulation includes all error sources from the preceding model.}
\label{tab:simcomparison}
\setlength{\tabcolsep}{10pt}
\vspace{4pt}\begin{tabular}{lcc}
\toprule
\makebox[.59\linewidth]{} & \makebox[\dimexpr .175\linewidth-3\tabcolsep\relax]{$|D_7^2\rangle$} & \makebox[\dimexpr .175\linewidth-3\tabcolsep\relax]{$|D_7^3\rangle$}\\
\midrule
Ideal Dicke-state emission & 1.99 & 2.96\\
$+$ Measured initial state & 1.82 & 2.69\\
$+$ Dissipation & 1.77 & 2.61\\
$+$ Refined couplings, detunings \& exchange phase & 1.65 & 2.13\\
Experiment & 1.63 & 2.07\\
\bottomrule
\end{tabular}
\end{table}

\suppfigure{figS13}{Dicke-state preparation and emission. (a) and (c) Joint population $P_{0,n}$ for a vacuum cavity and $n$ qubit excitations through preparation and emission. Vertical dashed lines mark the end of preparation. (b) and (d) Mean cavity photon number during emission. Points are measurements. The ideal curves follow excitation transfer from the cavity through preparation and emission in (a) and (c), and start from an ideal Dicke state in (b) and (d). The curves follow the models in Tables~\ref{tab:preparation_fidelity} and \ref{tab:simcomparison}, respectively. The darkest curves include dissipation and use the refined couplings, detunings, and exchange phase.}{fig:simcomparison}

\clearpage
\linespread{1.20}\selectfont
\renewcommand{\bibsection}{\section*{\refname}}